\documentclass[a4paper,11pt]{article}
\pdfoutput=1
\usepackage{jheppub}
\usepackage[T1]{fontenc}
\usepackage{amsmath,amssymb,amsthm,booktabs,graphicx,bm}
\usepackage{lmodern}
\usepackage{microtype}
\newtheorem{proposition}{Proposition}[section]
\newtheorem{theorem}[proposition]{Theorem}
\newtheorem{corollary}[proposition]{Corollary}
\newcommand{\Pee}{P_{ee}}
\newcommand{\Cemt}{C_{e|\mu\tau}}
\newcommand{\Cl}{C_{\ell_1}}
\newcommand{\dcp}{\delta_{\rm CP}}
\newcommand{\tr}{\operatorname{Tr}}
\newcommand{\Iint}{\mathcal{I}}
\newcommand{\ADNes}{\ensuremath{-1.60\%}}
\newcommand{\ADNesSevenFive}{\ensuremath{-1.59\%}}
\newcommand{\ADNprob}{\ensuremath{-2.44\%}}
\newcommand{\SKdevPct}{\ensuremath{7\%}}
\newcommand{\nightFrac}{\ensuremath{0.500}}
\newcommand{\etaMin}{\ensuremath{13.0}}
\newcommand{\etaMean}{\ensuremath{57.6}}
\newcommand{\coreFracPct}{\ensuremath{14.0\%}}
\newcommand{\kOneEight}{\ensuremath{0.130}}
\newcommand{\kOneFourteen}{\ensuremath{0.044}}
\newcommand{\purEight}{\ensuremath{0.733}}
\newcommand{\purFourteen}{\ensuremath{0.868}}
\newcommand{\neMean}{\ensuremath{88}}
\newcommand{\GMND}{\ensuremath{0.215}}
\newcommand{\GMNpureD}{\ensuremath{0.444}}
\newcommand{\GMNoverPct}{\ensuremath{106\%}}
\newcommand{\dPeeE}{\ensuremath{0.83}}
\newcommand{\dCeE}{\ensuremath{0.68}}
\newcommand{\dCeS}{\ensuremath{0.66}}
\newcommand{\dClE}{\ensuremath{0.71}}
\newcommand{\dGMNE}{\ensuremath{0.70}}
\newcommand{\dClS}{\ensuremath{0.43}}
\newcommand{\dGMNS}{\ensuremath{0.60}}
\newcommand{\dGMNpureE}{\ensuremath{-2.22}}
\newcommand{\dropPeePct}{\ensuremath{8.0\%}}
\newcommand{\dropCePct}{\ensuremath{2.8\%}}
\newcommand{\dropGMNDPct}{\ensuremath{27\%}}
\newcommand{\JDCl}{\ensuremath{8.6\times10^{-5}}}
\newcommand{\JDGMN}{\ensuremath{7.4\times10^{-4}}}
\newcommand{\threeLayerDevPct}{\ensuremath{53\%}}
\newcommand{\oceanDevPct}{\ensuremath{-4\%}}

\newcommand{\FOmedPct}{\ensuremath{5\%}}
\newcommand{\ClOverPct}{\ensuremath{21\%}}
\newcommand{\ADNMdevPct}{\ensuremath{12.7\%}}
\newcommand{\ADNMjuno}{\ensuremath{0.5\%}}
\newcommand{\ADNMtwelve}{\ensuremath{1.5\%}}
\newcommand{\SKdchiMax}{\ensuremath{1.8}}
\newcommand{\ADNVmax}{\ensuremath{-3.6\%}}

\newcommand{\dpurM}{\ensuremath{-0.29}}
\newcommand{\dSM}{\ensuremath{0.62}}
\newcommand{\dCeM}{\ensuremath{0.65}}
\newcommand{\dClM}{\ensuremath{0.40}}
\newcommand{\dGMNM}{\ensuremath{0.56}}

\newcommand{\margGMNrange}{\ensuremath{[0.35,\,1.05]}}
\newcommand{\margGMNposPct}{\ensuremath{98\%}}
\newcommand{\gainRange}{0.676$--$0.891}
\newcommand{\SKdCe}{\ensuremath{0.012}}
\newcommand{\sigHK}{\ensuremath{3.7}}
\newcommand{\sigHKtw}{\ensuremath{4.2}}
\newcommand{\sigCC}{\ensuremath{3.9}}
\newcommand{\gainTen}{\ensuremath{0.874}}
\newcommand{\gainEv}{\ensuremath{0.822}}
\newcommand{\CeVac}{\ensuremath{0.378}}
\newcommand{\CeNuTwo}{\ensuremath{0.917}}
\newcommand{\GMNvac}{\ensuremath{0.036}}
\newcommand{\GMNnuTwo}{\ensuremath{0.444}}
\newcommand{\ClVac}{\ensuremath{0.892}}
\newcommand{\ClNuTwo}{\ensuremath{1.970}}
\newcommand{\foCeFifty}{\ensuremath{1\%}}
\newcommand{\foCeTwenty}{\ensuremath{7\%}}
\newcommand{\locCeFifty}{\ensuremath{14\%}}
\newcommand{\gainDev}{\ensuremath{4\%}}
\newcommand{\foClFifty}{\ensuremath{43\%}}
\newcommand{\dmSlope}{\ensuremath{1.72}}
\newcommand{\dmHK}{\ensuremath{16\%}}
\newcommand{\dmMone}{\ensuremath{+0.09\%}}
\newcommand{\dmMthree}{\ensuremath{+0.25\%}}
\newcommand{\dmVone}{\ensuremath{-5.3\%}}
\newcommand{\dmVthree}{\ensuremath{-13.9\%}}
\newcommand{\HKVstat}{\ensuremath{2.2\times10^{-13}}}
\newcommand{\HKVsyst}{\ensuremath{2.5\times10^{-13}}}
\newcommand{\HKVsystdm}{\ensuremath{2.5\times10^{-13}}}

\newcommand{\HKMsystMax}{\ensuremath{0.54}}
\newcommand{\resReachSixOne}{\ensuremath{2.6\times10^{-12}}}
\newcommand{\resReachSixTen}{\ensuremath{4.5\times10^{-12}}}
\newcommand{\resMaxFive}{\ensuremath{0.70}}

\title{Day--night asymmetry and flavour-mode correlations of mass-decohered three-flavour solar neutrinos}
\author{Ajay Singh Rawat$^{1}$,}
\author{Bipin Singh Koranga$^{1}$,}
\author{Vivek Kumar Nautiyal$^{2}$}

\affiliation{$^{1}$Department of Physics, Kirori Mal College, University of Delhi, Delhi 110007, India}

\affiliation{$^{2}$Department of Physics, Chaudhary Charan Singh University, Meerut 250004, India}

\emailAdd{ajaysingh260805@gmail.com}
\emailAdd{bskoranga@kmc.du.ac.in}
\emailAdd{viveknautiyal01@gmail.com}

\abstract{Solar $^8$B neutrinos reach the Earth as a mixed state of mass eigenstates, and at night the Earth regenerates their $\nu_e$ component. We treat Earth crossing as an open quantum system and ask what the day--night asymmetry measures about the quantum state of these neutrinos, and what it cannot measure. Decoherence with Lindblad operators that are functions of the local Hamiltonian (class M) acts on solar neutrinos only inside the Earth, and any Lindblad evolution with Hermitian jump operators produces entropy, so the night--day change of the von Neumann entropy witnesses it. To first order in the potential and to all orders in the decoherence rate, regeneration splits into a local term set by the density at the detector and interference terms that class-M decoherence damps as $e^{-\Gamma d}$ with the distance $d$ of a density change from the detector. The energy-averaged asymmetry is therefore nearly blind to class-M decoherence: with a standard-solar-model source, PREM with a crustal top layer and the Super-Kamiokande response we predict $A_{\rm DN}=\ADNesSevenFive$, which changes by less than $\ADNMjuno$ for rates allowed by reactor data. Mass-basis decoherence (class V) adds an incoherent relaxation that enlarges the asymmetry; with systematic uncertainties included, Hyper-Kamiokande could probe it down to $\HKVsystdm$\,eV inside the Earth. The $e|\mu\tau$ concurrence is a function of $P_{ee}$ and the purity, so the measured asymmetry is a measurement of its night--day change: the Super-Kamiokande data show at $3.1\sigma$ that Earth crossing increases the flavour entanglement of solar neutrinos, by $(1.12\pm0.36)\times10^{-2}$. Decoherence acting only in the Earth would bias the solar value of $\Delta m^2_{21}$ by up to $\dmVthree$. In short, the asymmetry measures the Earth-induced change of flavour entanglement but not the coherence of the neutrino inside the Earth. Genuinely three-flavour correlations change by $\sim10^{-3}$ and are not observable; probability-only formulas misjudge them by a factor of two.}


\begin{document}
\maketitle
\flushbottom

\section{Introduction}\label{sec:intro}

High-energy $^8$B solar neutrinos are converted adiabatically into the second mass eigenstate by the Mikheyev--Smirnov--Wolfenstein (MSW) mechanism~\cite{Wolfenstein:1977ue,Mikheyev:1985zog}. The relative phases of the mass components are averaged out by the spread in production point, energy and time~\cite{Dighe:1999id}, and the wave packets of different mass eigenstates separate long before they reach the Earth~\cite{Giunti:2003ax,Kersten:2015kio}, so the neutrinos arrive as an incoherent mixture of mass eigenstates. At night the Earth regenerates the $\nu_e$ component~\cite{Akhmedov:2004rq,Ioannisian:2004vv,Bakhti:2020tcj}. Super-Kamiokande (SK) has measured the resulting day--night asymmetry, $A_{\rm DN}=(-2.74\pm0.83\pm0.32)\%$ for the combined SK-I--IV data at $\Delta m^2_{21}=7.5\times10^{-5}$\,eV$^2$, $3.1\sigma$ from zero, against an expectation of $-1.72\%$~\cite{Super-Kamiokande:2023jbt}; SNO reports an asymmetry consistent with zero~\cite{SNO:2011hxd}. Regeneration is the only oscillation signal of solar neutrinos that is generated inside the Earth, and the detectors of the next decade will establish it with high significance~\cite{Hyper-Kamiokande:2018ofw,Capozzi:2018dat,Bakhti:2020tcj}.

This paper uses the day--night effect as a controlled setting for two questions about the quantum state of solar neutrinos. The first concerns flavour entanglement. A flavour superposition is a single excitation shared among flavour modes, a mode-entangled state~\cite{vanEnk:2005,Blasone:2007vw}, and entanglement and coherence measures have been studied for pure three-flavour states, matter effects and wave packets~\cite{Banerjee:2015mha,Jha:2020qxb,Li:2022zyc,Ettefaghi:2020otm,Banerjee:2026tri,Konwar:2026res}. The solar state is mixed, so the relevant measures must be evaluated on its density matrix, and the question is how Earth crossing changes them between day and night, and how the answer changes from two to three flavours. The second concerns coherence. Quantum decoherence from new physics, for example from quantum gravity, is usually described by a Lindblad term in the evolution equation~\cite{Lindblad:1975ef,Gorini:1975nb,Benatti:2000ph,Lisi:2000zt}. It has been constrained with solar and KamLAND data~\cite{Fogli:2007tx,deHolanda:2019tuf,BalieiroGomes:2016ykp}, with accelerator, atmospheric and reactor neutrinos~\cite{Coloma:2018idr,Carpio:2017nui,DeRomeri:2023dht}, and very recently with JUNO~\cite{Beccaria:2026juno}. How decoherence acts inside matter depends on the choice of Lindblad operators~\cite{Carpio:2017nui,Coloma:2018idr,Domi:2024ypm}. Because the solar state is already diagonal in the mass basis, the day--night effect isolates what happens during Earth crossing, and it is natural to ask what the measured asymmetry says about coherence inside the Earth.

The answer can be stated in one line: the day--night asymmetry measures how much Earth crossing changes the flavour entanglement of solar neutrinos, but it does not test whether they remain coherent inside the Earth. In detail, our main results are:
\begin{itemize}
\item For decoherence whose Lindblad operators are functions of the local Hamiltonian (class~M), the solar trajectory outside the Earth is decoherence-free, whereas decoherence diagonal in the vacuum mass basis (class~V) acts in the Sun, where it is already strongly constrained (proposition~\ref{prop:where}). Both classes are unital, so the night state is majorised by the day state and the night--day change of the von Neumann entropy is non-negative and vanishes for unitary propagation (theorem~\ref{thm:unital}).
\item To first order in the Earth potential and to all orders in the decoherence rate, the regeneration splits into a local term fixed by the density at the detector and interference terms generated at density changes along the chord (proposition~\ref{prop:firstorder}). Class-M decoherence damps the interference terms by $e^{-\Gamma d}$ for a structure at distance $d$ from the detector, the analogue of the attenuation by finite energy resolution~\cite{Ioannisian:2004vv,Bakhti:2020tcj}, and leaves the local term, which carries the energy-averaged asymmetry, unchanged. Numerically, the asymmetry changes by less than $\ADNMjuno$ for rates allowed by JUNO, and by at most $\ADNMdevPct$ for any rate, through the interference terms of the shallow crust. The measured asymmetry is therefore not evidence for coherence over Earth-scale distances.
\item Class~V suppresses the local term by $1/(1+\Gamma^2/\omega_{21}^2)$ but induces an incoherent relaxation that grows with chord length and increases the asymmetry, up to $\ADNVmax$. The SK data do not yet constrain it; ten years of Hyper-Kamiokande data would probe $\Gamma\gtrsim\HKVsystdm$\,eV inside the Earth, comparable to the present JUNO reach in the crust. Decoherence acting in the Earth but not in the Sun would shift the solar value of $\Delta m^2_{21}$ inferred from the asymmetry by up to $\dmVthree$ at rates allowed by JUNO, whereas energy-conserving decoherence leaves the solar--reactor comparison unbiased (section~\ref{sec:dm21}).
\item By day the concurrence of the solar state is twice the spread of the solar weights $k_i$ over the $\nu_e$ content of the mass states, interpolating between the vacuum value and the pure $|\nu_2\rangle$ value; at night it changes by a gain times $\Delta\Pee$, so the Earth's entangling power is fixed by the density at the detector, and the SK asymmetry implies a $3.1\sigma$ increase of the flavour entanglement at night (sections~\ref{sec:analytic} and~\ref{sec:pheno}).
\item The $e|\mu\tau$ concurrence is an exact function of $\Pee$ and of the purity of the state; for unitary propagation its night--day change re-expresses the asymmetry, and decoherence lowers it by an amount set by the purity loss (propositions~\ref{prop:quad} and~\ref{prop:purity}). The genuinely three-flavour correlations, the $\ell_1$ coherence and the genuine multiparticle negativity (GMN), change by $\sim10^{-4}$--$10^{-3}$; their values depend on the energy information used to assign the state as strongly as on the oscillation parameters, and formulas that depend only on flavour probabilities fail for the mixed state.
\end{itemize}
To our knowledge, the decomposition of Earth regeneration in the presence of decoherence, the blindness of the energy-averaged asymmetry to class-M decoherence and the analysis of the day--night asymmetry as a decoherence probe have not been given before; earlier solar-neutrino decoherence analyses used the day--night data as one input among many~\cite{deHolanda:2019tuf,Fogli:2007tx}.

Section~\ref{sec:state} describes the arriving state, section~\ref{sec:open} the open-system description of Earth crossing, section~\ref{sec:measures} the entanglement measures and section~\ref{sec:exact} their exact properties. Section~\ref{sec:firstorder} derives the first-order theory and section~\ref{sec:analytic} the analytic day and night entanglement, section~\ref{sec:numerics} the numerical framework, and section~\ref{sec:results} the results. Sections~\ref{sec:discussion} and~\ref{sec:conclusions} discuss and conclude.

\section{The solar state at the Earth}\label{sec:state}

\paragraph{Conventions.} Flavour and mass states are related by $|\nu_\alpha\rangle=\sum_iU^*_{\alpha i}|\nu_i\rangle$, with $U$ in the standard parametrisation~\cite{ParticleDataGroup:2024cfk}. In the mass basis the Hamiltonian is $H(x)=H_0+V(x)\Pi_e$, with $H_0={\rm diag}(\varepsilon_i)$, $\varepsilon_i=m_i^2/2E$, $\omega_{ij}=\varepsilon_i-\varepsilon_j$, $V=\sqrt2G_FN_e$ and $(\Pi_e)_{ij}=U^*_{ei}U_{ej}$. The flavour-basis density matrix is $\rho^{(f)}=U\rho\,U^\dagger$, and $\Pee=\rho^{(f)}_{ee}$.

\paragraph{Day state.} A $^8$B neutrino produced at radius $r$ is a $\nu_e$; expanded in the local matter eigenstates it has weights $|\langle\nu_e|\nu_i^m(r)\rangle|^2$, where $\nu_3^m$ is identified by its overlap with $\nu_3$ and $\nu_1^m$ is the lower of the other two levels. After adiabatic propagation and the loss of relative phases,
\begin{equation}\label{eq:rhoD}
\rho_D=\sum_{i=1}^3k_i|\nu_i\rangle\langle\nu_i|,\qquad k_i(E)=\int dr\,f_{\rm B}(r)\,|\langle\nu_e|\nu_i^m(r)\rangle|^2 ,
\end{equation}
where $f_{\rm B}$ is the $^8$B production distribution. Because $\rho_D$ is linear in the weights, averaging over the production region is exact at the level of the state. We use the B16-GS98 standard solar model~\cite{Vinyoles:2016djt} (variant: B16-AGSS09); the mean production density is $\langle n_e\rangle=\neMean\,N_A$\,cm$^{-3}$. For $E=8$--$14$\,MeV, $k_1$ falls from $\kOneEight$ to $\kOneFourteen$ and $k_3\simeq0.025$.

\paragraph{Why the state is mixed.} Averaging over production point, energy and time~\cite{Dighe:1999id} alone would make $\rho_D$ a mixture of ignorance, each neutrino being in a pure superposition. The mass components, however, also separate as wave packets: the coherence length $L_{\rm coh}\simeq4\sqrt2E^2\sigma_x/\Delta m^2_{21}$~\cite{Giunti:2003ax,Kersten:2015kio} is $\lesssim10^6$\,km for $E\le14$\,MeV and a production width $\sigma_x\lesssim10^{-10}$\,m, two orders of magnitude below 1\,AU. The $\nu_1$ and $\nu_2$ components reach the Earth separately, and the flavour state of each neutrino, after tracing out its spatial degrees of freedom, is $\rho_D$. Mixed-state measures are therefore the appropriate ones.

\paragraph{Two-flavour benchmark.} For $\theta_{13}=0$, $k_3=0$, and with $f_{1,2}=k_{1,2}$, the night state after a chord is $P_N=f_1(1-P_{2e})+f_2P_{2e}$, so $P_N-P_D=(f_2-f_1)\epsilon$ with $\epsilon=P_{2e}-\sin^2\theta_{12}$. For a slab of constant density, $\epsilon=\sin2\theta_m\sin2(\theta_m-\theta)\sin^2(\Delta m_m^2L/4E)$. The two-flavour state is a two-qubit X state in the mode picture with concurrence $C=2|\rho_{e\mu}|$~\cite{Wootters:1997id}.

\paragraph{From rates to probabilities.} SK detects elastic scattering (ES), which also responds to $\nu_{\mu,\tau}$. With $\varrho_\sigma=\sigma_{\mu}/\sigma_e\simeq0.155$, a rate asymmetry corresponds to a probability change larger by the dilution factor $1+\varrho_\sigma/[P_D(1-\varrho_\sigma)]\simeq1.6$. We compute rates directly from the cross sections below.

\section{Earth crossing as an open quantum system}\label{sec:open}

We describe propagation by
\begin{equation}\label{eq:lindblad}
\frac{d\rho}{dx}=-i[H(x),\rho]+\mathcal{D}(\rho),\qquad \mathcal{D}(\rho)=\sum_k\Big(L_k\rho L_k^\dagger-\tfrac12\{L_k^\dagger L_k,\rho\}\Big),
\end{equation}
with Hermitian $L_k$~\cite{Lindblad:1975ef,Gorini:1975nb,Benatti:2000ph}. The physical content depends on the basis in which $\mathcal{D}$ is diagonal~\cite{Carpio:2017nui,Coloma:2018idr,Domi:2024ypm}. We consider two classes of pure dephasing:
\begin{itemize}
\item \emph{Class M} (``matter''): the $L_k$ are functions of the local Hamiltonian $H(x)$. Then $\mathcal{D}(\rho)=-\sum_{i\ne j}\Gamma_{ij}\tilde P_i\rho\tilde P_j$, with $\tilde P_i(x)$ the eigenprojectors of $H(x)$: coherences between local energy eigenstates decay at rates $\Gamma_{ij}$, and energy is conserved. Models in which the full Hamiltonian is the Lindblad operator, such as the microscopic model of gravitationally induced decoherence of ref.~\cite{Domi:2024ypm}, belong to this class.
\item \emph{Class V} (``vacuum''): the $L_k$ are functions of $H_0$. Then $\mathcal{D}(\rho)=-\sum_{i\ne j}\Gamma_{ij}P_i\rho P_j$ with $P_i=|\nu_i\rangle\langle\nu_i|$, the phenomenological model with constant decoherence parameters in the mass basis~\cite{Lisi:2000zt,Fogli:2007tx,Coloma:2018idr}.
\end{itemize}
In vacuum the two classes coincide. We take $\Gamma_{ij}=\Gamma\,(E/E_0)^n$ for all $i\ne j$ with $E_0=10$\,MeV; in the convention $E_0=1$\,GeV of refs.~\cite{Fogli:2007tx,Beccaria:2026juno} the coefficient is $\gamma_0=\Gamma\times100^n$. Since $k_3$ is small and $\omega_{31}\gg\omega_{21}$, only $\Gamma_{21}$ matters for solar neutrinos in the Earth.

\begin{proposition}[Where decoherence acts]\label{prop:where}
In class M the arriving state $\rho_D$ is independent of $\Gamma_{ij}$, and decoherence acts on solar neutrinos only inside the Earth. In class V decoherence acts in the Sun.
\end{proposition}
\begin{proof}
$\mathcal{D}_M(\rho)=0$ whenever $\rho$ commutes with $H(x)$. Adiabatic propagation keeps the phase-averaged state diagonal in the local eigenbasis of the Sun, and the vacuum state $\rho_D$ is diagonal in the eigenbasis of $H_0$. At Earth entry $H$ changes to $H_0+V\Pi_e$, which does not commute with $\rho_D$. In class V, $\mathcal{D}_V$ does not vanish on states diagonal in the solar matter basis, which differs from the mass basis.
\end{proof}
Class V is therefore constrained by the solar interior: the combined solar and KamLAND analysis of ref.~\cite{Fogli:2007tx} gives $\gamma_0<0.67\times10^{-24}$\,GeV for $n=0$ (95\% C.L.). Class M is constrained in the Sun only through non-adiabatic effects, and otherwise by reactor experiments, where matter and mass bases nearly coincide: $\gamma<6.8\times10^{-22}$\,GeV from KamLAND (95\% C.L.)~\cite{BalieiroGomes:2016ykp} and $\gamma_{21}=\gamma_{31}<2.87\times10^{-22}$\,GeV from 207 days of JUNO data (90\% C.L.)~\cite{Beccaria:2026juno}, both for $n=0$.

\begin{theorem}[Unitality and entropy production]\label{thm:unital}
For both classes the map $\Phi:\rho_D\mapsto\rho_N$ is completely positive, trace preserving and unital. Hence $\rho_N\prec\rho_D$ (majorisation), $S(\rho_N)\ge S(\rho_D)$ and $\tr\rho_N^2\le\tr\rho_D^2$, with equality for unitary propagation. Moreover
\begin{equation}\label{eq:purityloss}
\frac{d}{dx}\tr\rho^2=-2\sum_{i\ne j}\Gamma_{ij}\,|\langle\tilde\imath|\rho|\tilde\jmath\rangle|^2 ,
\end{equation}
with $|\tilde\imath\rangle$ the local eigenstates of $H(x)$ (class M) or the mass eigenstates (class V).
\end{theorem}
The night--day change of the von Neumann entropy, $\Delta S=S(\rho_N)-S(\rho_D)$, is thus a witness of decoherence inside the Earth: it vanishes identically for unitary propagation, for any density profile. It is a property of the state, not a measured quantity; section~\ref{sec:firstorder} shows which part of the observable regeneration responds to decoherence.

\section{Flavour-mode entanglement of the mixed state}\label{sec:measures}

In the mode picture $|\nu_e\rangle=|100\rangle$, $|\nu_\mu\rangle=|010\rangle$, $|\nu_\tau\rangle=|001\rangle$~\cite{Blasone:2007vw,Banerjee:2015mha}, every single-neutrino state is a $3\times3$ density matrix $\rho^{(f)}$ on the single-excitation subspace $\mathcal{H}_1\subset(\mathbb{C}^2)^{\otimes3}$. The following closed forms hold on $\mathcal{H}_1$ (appendix~\ref{app:proofs}).
\begin{itemize}
\item Tracing out one mode leaves a two-qubit X state with concurrence~\cite{Wootters:1997id} $C_{\alpha\beta}=2|\rho^{(f)}_{\alpha\beta}|$; the flavour-basis $\ell_1$ coherence~\cite{Baumgratz:2014} is $\Cl=\sum_{\alpha\ne\beta}|\rho^{(f)}_{\alpha\beta}|=\sum_{\alpha<\beta}C_{\alpha\beta}$~\cite{Ettefaghi:2020otm}.
\item The negativity~\cite{Peres:1996dw,Vidal:2002zz} of the cut $\alpha|\beta\gamma$ is $N_{\alpha|\beta\gamma}=(|\rho^{(f)}_{\alpha\beta}|^2+|\rho^{(f)}_{\alpha\gamma}|^2)^{1/2}$; the partial transpose has a single negative eigenvalue. We write $\Cemt=2N_{e|\mu\tau}$, which equals the one-to-other concurrence for pure states.
\item The GMN~\cite{Jungnitsch:2011,Hofmann:2014} is, by conic duality, $\mathrm{GMN}(\rho)=\min\{\sum_kN_{k|{\rm rest}}(R_k):R_k\ge0,\ \sum_kR_k=\rho\}$, a convex program with three $3\times3$ semidefinite variables. It vanishes if and only if $\rho$ is biseparable and equals $\min_\alpha[P_\alpha(1-P_\alpha)]^{1/2}$ for pure states.
\end{itemize}
For pure states, several tripartite measures used in the neutrino literature are functions of the flavour probabilities $P_\alpha=\rho^{(f)}_{\alpha\alpha}$ alone~\cite{Banerjee:2015mha,Jha:2020qxb,Li:2022zyc}. A function of the populations takes the same value on $\rho$ and on its dephased counterpart ${\rm diag}(P_\alpha)$, which is classical; such a function cannot be an entanglement measure for mixed states, and at fixed populations the pure-state values only bound $\Cl$, $N_{\alpha|\beta\gamma}$ and the GMN from above.

\paragraph{Operational meaning.} Whether single-particle mode entanglement is entanglement in the operational sense is debated. Under the superselection rule for particle number, here lepton number, the operational entanglement of particles of Wiseman and Vaccaro vanishes for every single-particle state~\cite{Wiseman:2003}; see ref.~\cite{Bartlett:2007} for a review. Mode entanglement becomes operationally accessible with a shared phase reference or when the excitation is transferred to distinct particles~\cite{vanEnk:2005,Blasone:2007vw}. We use the mode picture only in this sense: the measures quantify flavour coherence in the basis selected by charged-current production and detection, they are basis dependent (theorem~\ref{thm:embed}), and no Bell-type claim is made.

\section{Exact relations}\label{sec:exact}

\begin{proposition}[Concurrence, $\Pee$ and purity]\label{prop:quad}
For unitary propagation, with $c\equiv P_{3\to e}=|(SU)_{e3}|^2$,
\begin{equation}\label{eq:quad}
\Cemt^2=4\big[(k_1+k_2)\Pee-\Pee^2-k_1k_2(1-c)-k_3c\,(k_1+k_2-k_3)\big].
\end{equation}
At fixed energy $\Cemt$ is a single-valued function of $\Pee$ as long as the Earth leaves $P_{3\to e}$ unchanged (during the day $c=|U_{e3}|^2$); it is independent of $\theta_{23}$ and $\dcp$.
\end{proposition}

\begin{proposition}[Concurrence--purity identity]\label{prop:purity}
For any state of two flavours, $C^2=2\tr\rho^2-1-(2\Pee-1)^2$. Consequently, for a decohered night state, $C_N^2=C^2_{\rm unit}(P_N)-2\,(\tr\rho_D^2-\tr\rho_N^2)$, where $C^2_{\rm unit}(P)$ is eq.~\eqref{eq:quad} at $\theta_{13}=0$: at fixed survival probability, the concurrence deficit is twice the purity loss.
\end{proposition}

\begin{theorem}[Isometric embedding at $\theta_{13}=0$]\label{thm:embed}
For $\theta_{13}=0$, day and night states are supported on ${\rm span}\{|\nu_e\rangle,|\nu_\mu'\rangle\}$ with $|\nu_\mu'\rangle=c_{23}|\nu_\mu\rangle-s_{23}|\nu_\tau\rangle$; $\Cemt$ equals the two-flavour concurrence, $|\rho_{\mu\tau}|=c_{23}s_{23}(1-\Pee)$, and the state is genuinely tripartite entangled if and only if $C\ne0$ and $c_{23}s_{23}\ne0$. The genuine tripartite entanglement is then produced entirely by the $\mu$--$\tau$ rotation and is a basis-dependent label.
\end{theorem}
Propositions~\ref{prop:quad} and~\ref{prop:purity} imply that the $e|\mu\tau$ concurrence carries no information beyond $\Pee$ and the purity. For unitary propagation the purity is conserved (theorem~\ref{thm:unital}), so $\Delta\Cemt$ re-expresses the regeneration; with decoherence it is lowered at fixed $\Pee$.

\section{First-order theory of regeneration with decoherence}\label{sec:firstorder}

The Earth potential is small: $\epsilon=2EV/\Delta m^2_{21}\lesssim0.05$ in the mantle at 10\,MeV. We expand to first order in $V$ but keep the decoherence rates to all orders. Let $0\le x\le L$ run along the chord from the entry point to the detector, and define the interference integral
\begin{equation}\label{eq:I}
\Iint_{ij}(\Gamma)=V(0^+)\,e^{-i\Phi_{ij}(0)-\Gamma_{ij}L}+\int_0^L dx\,V'(x)\,e^{-i\Phi_{ij}(x)-\Gamma_{ij}(L-x)},\qquad \Phi_{ij}(x)=\int_x^L\omega^m_{ij}\,dx',
\end{equation}
where $V'$ includes the discontinuities of the profile as $\delta$ functions and $\omega_{ij}^m$ is the local level splitting (using it instead of $\omega_{ij}$ in the phases resums the secular terms).

\begin{proposition}[Local and interference terms]\label{prop:firstorder}
To first order in $V$, the night state at the detector is $\rho_N=\rho_D+\delta\rho$ with, for $i\ne j$,
\begin{equation}\label{eq:drho}
\delta\rho^{\rm M}_{ij}=(k_i-k_j)(\Pi_e)_{ij}\,\frac{V(L)-\Iint_{ij}}{\omega_{ij}},\qquad
\delta\rho^{\rm V}_{ij}=(k_i-k_j)(\Pi_e)_{ij}\,\frac{V(L)-\Iint_{ij}}{\omega_{ij}-i\Gamma_{ij}} ,
\end{equation}
and $\delta\Pee=\sum_{i\ne j}U_{ei}\,\delta\rho_{ij}U^*_{ej}$. In class V, at second order, decoherence also transfers population incoherently between mass eigenstates at the rate $R_{ij}=2\Gamma_{ij}V^2|U_{ei}U_{ej}|^2/(\omega_{ij}^2+\Gamma_{ij}^2)$, which adds
\begin{equation}\label{eq:relax}
\delta\Pee^{\rm relax}=\sum_{i<j}(k_j-k_i)\big(|U_{ei}|^2-|U_{ej}|^2\big)\int_0^LR_{ij}\,dx .
\end{equation}
\end{proposition}
For $\Gamma=0$ both expressions reduce to $(k_i-k_j)(\Pi_e)_{ij}(B_{ij}+iA_{ij})$, with $A$ and $B$ the cosine and sine transforms of the potential along the chord~\cite{Akhmedov:2004rq}; the decomposition follows by integration by parts (appendix~\ref{app:proofs}). Three consequences follow.

\begin{corollary}[Blindness of the averaged asymmetry]\label{cor:blind}
Averaging over energy removes the interference terms of structures beyond the attenuation length~\cite{Ioannisian:2004vv,Bakhti:2020tcj}. The remaining local term,
\begin{equation}\label{eq:local}
\delta\Pee^{\rm loc}=2\sum_{i<j}(k_i-k_j)|U_{ei}U_{ej}|^2\frac{V(L)}{\omega_{ij}}\simeq\tfrac12\,c_{13}^6(f_2-f_1)\sin^22\theta_{12}\,\frac{2EV(L)}{\Delta m^2_{21}},
\end{equation}
is independent of class-M decoherence at this order. In class V it is multiplied by $1/(1+\Gamma_{21}^2/\omega_{21}^2)$.
\end{corollary}
Physically, the local term is the change of flavour content of a state that is diagonal in the local eigenbasis at the detector: it is the ``incoherent regeneration'' of ref.~\cite{Dighe:1999id} and survives the complete loss of coherence inside the Earth. The interference terms, which carry the oscillatory energy and nadir-angle dependence and the information on remote structures, are the only part that tests coherence along the chord.

\begin{corollary}[Decoherence as attenuation]\label{cor:atten}
A density change at distance $d$ from the detector contributes to $\delta\Pee$ with the factor $e^{-\Gamma_{21}d}$. Finite energy resolution suppresses the same contribution by a factor that falls off on the attenuation length $\lambda_{\rm att}=l_\nu E/(\pi\sigma_E)$, with $l_\nu=4\pi E/\Delta m^2_{21}$~\cite{Ioannisian:2004vv,Bakhti:2020tcj}. Class-M decoherence is visible in energy-resolved data only if $\Gamma_{21}\gtrsim1/\lambda_{\rm att}$, and only through structures closer than $\lambda_{\rm att}$.
\end{corollary}

\begin{corollary}[Class V: suppression and relaxation]\label{cor:classV}
In class V the local term is suppressed, while eq.~\eqref{eq:relax} grows linearly with the chord length and moves population from $\nu_2$ to $\nu_1$, increasing $\Pee$. The relaxation dominates for long chords when $\Gamma_{21}\sim\omega_{21}$, so class-V decoherence can increase the asymmetry.
\end{corollary}
For a uniform slab, eq.~\eqref{eq:drho} reproduces the exact result that dephasing in the energy eigenbasis replaces $\sin^2(\phi/2)$ by $(1-e^{-\Gamma L}\cos\phi)/2$, whose oscillation average is that of unitary propagation. Over PREM chords and $6$--$14$\,MeV, eqs.~\eqref{eq:drho}--\eqref{eq:relax} agree with the full numerical propagation with a median relative deviation of $\FOmedPct$ (table~\ref{tab:validation}).

\section{Entanglement by day and by night: analytic results}\label{sec:analytic}

\begin{figure}[t]
\centering
\includegraphics[width=\textwidth]{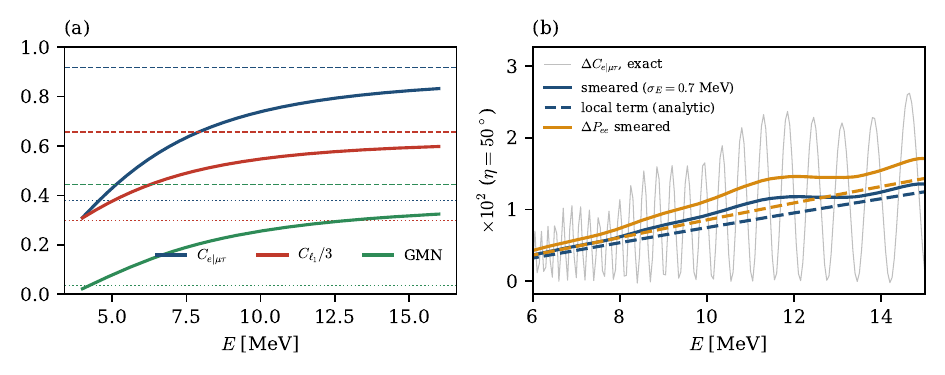}
\caption{(a) Day-state entanglement versus energy, with the vacuum-averaged limit $k_i=|U_{ei}|^2$ (dotted) and the adiabatic limit $|\nu_2\rangle$ (dashed) of proposition~\ref{prop:dayvar}. (b) Night $-$ day changes on a mantle chord ($\eta=50^\circ$): exact $\Delta\Cemt$ (grey), smeared with a 0.7\,MeV Gaussian (solid), and the analytic local terms of eqs.~\eqref{eq:local} and~\eqref{eq:entpower} (dashed); orange: $\Delta\Pee$.}
\label{fig:analytic}
\end{figure}

\paragraph{Day.} The day state is diagonal in the mass basis, so its flavour coherences are $\rho^{(f)}_{\alpha\beta}=\sum_ik_iU_{\alpha i}U^*_{\beta i}$, and with $w_i\equiv|U_{ei}|^2$
\begin{gather}\label{eq:dayvar}
P_D=\sum_ik_iw_i,\qquad (\rho_D^2)_{ee}=\sum_ik_i^2w_i,\\
\Cemt^{\,2}(\rho_D)=4\Big[\sum_ik_i^2w_i-\Big(\sum_ik_iw_i\Big)^2\Big]=4\,{\rm Var}_w(k).
\end{gather}
\begin{proposition}[Day-state concurrence as a variance]\label{prop:dayvar}
The day-state $e|\mu\tau$ concurrence is twice the standard deviation of the solar weights $k_i$ over the distribution $w_i=|U_{ei}|^2$ of $\nu_e$ among the mass states. It vanishes if and only if all $k_i$ with $w_i\ne0$ are equal, i.e.\ for an equal-weight (maximally mixed) solar state, and it is independent of $\theta_{23}$ and $\dcp$.
\end{proposition}
The limits follow at once. At low energy, where matter effects in the Sun vanish and the phases average, $k_i=w_i$ and $\Cemt=2[\sum_iw_i^3-(\sum_iw_i^2)^2]^{1/2}=\CeVac$; the $\ell_1$ coherence is $\ClVac$ and the GMN only $\GMNvac$. In the adiabatic high-energy limit $k_i\to\delta_{i2}$ the state becomes the pure state $|\nu_2\rangle$, with $\Cemt=2|U_{e2}|(1-|U_{e2}|^2)^{1/2}=\CeNuTwo$, $\Cl=\ClNuTwo$ and ${\rm GMN}=\min_\alpha[|U_{\alpha2}|^2(1-|U_{\alpha2}|^2)]^{1/2}=\GMNnuTwo$. The $^8$B state interpolates between the two (figure~\ref{fig:analytic}a): solar neutrinos are flavour entangled by day because the MSW effect makes the mass weights unequal, and the entanglement grows with energy as the state approaches $|\nu_2\rangle$. Since the GMN program admits the decomposition with all weight on one cut, ${\rm GMN}\le\min_\alpha N_{\alpha|\beta\gamma}$ for every state, which the day state satisfies with a large gap (0.26 against 0.37 at 10\,MeV); the gap measures how far the mixed state is from the pure-state formulas.

\paragraph{Night.} Differentiating eq.~\eqref{eq:quad} at fixed $P_{3\to e}$ gives the night--day change of the concurrence to first order,
\begin{equation}\label{eq:gain}
\Delta\Cemt=G\,\Delta\Pee,\qquad G=\frac{2\,(k_1+k_2-2P_D)}{\Cemt(\rho_D)} ,
\end{equation}
a gain that depends only on the day state. It is $G=\gainTen$ at 10\,MeV and almost constant over the $^8$B range, and it reproduces the full numerical $\Delta\Cemt$ along PREM chords to $\gainDev$. Inserting the local term of eq.~\eqref{eq:local} gives the \emph{entangling power} of the Earth for the energy-averaged state,
\begin{equation}\label{eq:entpower}
\langle\Delta\Cemt\rangle\simeq G\,\delta\Pee^{\rm loc}=\frac{2(k_1+k_2-2P_D)}{\Cemt(\rho_D)}\;2\sum_{i<j}(k_i-k_j)|U_{ei}U_{ej}|^2\frac{V(L)}{\omega_{ij}} ,
\end{equation}
which is proportional to the potential at the detector, like the asymmetry itself. More generally, every pairwise coherence changes as $\Delta|\rho^{(f)}_{\alpha\beta}|={\rm Re}[\rho^{(f)*}_{\alpha\beta}\delta\rho^{(f)}_{\alpha\beta}]/|\rho^{(f)}_{\alpha\beta}|$ with $\delta\rho^{(f)}=U\delta\rho\,U^\dagger$ and $\delta\rho$ of eq.~\eqref{eq:drho}. Two cases need care. For $\Delta\Cemt$ the full first-order expression agrees with the numerics to $\foCeFifty$ ($\foCeTwenty$) on a mantle (core) chord, and the local term reproduces the energy-smeared change to $\locCeFifty$ (figure~\ref{fig:analytic}b). For $\Cl$ the first-order changes of the $e\mu$, $e\tau$ and $\mu\tau$ coherences nearly cancel, so the first-order formula misses $\Delta\Cl$ by $\foClFifty$; the $\ell_1$ coherence and the GMN are controlled by second-order terms and have to be computed numerically. Under decoherence, eq.~\eqref{eq:gain} acquires the purity correction of proposition~\ref{prop:purity}, and in class V the local term, and with it the entangling power, is reduced by $1/(1+\Gamma_{21}^2/\omega_{21}^2)$.

\section{Numerical framework}\label{sec:numerics}

\paragraph{Inputs.} Table~\ref{tab:inputs} lists the inputs. The oscillation parameters are the NuFIT~6.0 best fit for normal ordering~\cite{Esteban:2024eli}. The Earth is PREM~\cite{Dziewonski:1981xy} with $Y_e=0.494$ in the mantle and crust and $0.468$ in the core; because the energy-averaged asymmetry is set by the density at the detector (corollary~\ref{cor:blind}), we replace the PREM ocean layer by a 3\,km crustal layer of density 2.6\,g\,cm$^{-3}$ at the detector site. Variants use a three-layer model, the five-shell parametrisation of ref.~\cite{Lisi:1997yc}, PREM with its ocean layer, a single production density and the B16-AGSS09 model.

\paragraph{Propagation.} Chords are split into steps of at most 25\,km that never straddle a shell boundary, with the density at the midpoint. For unitary and class-M evolution each step is the exact solution: in the local eigenbasis the coherences are multiplied by $e^{-i(\lambda_i-\lambda_j)h-\Gamma_{ij}h}$. Class V uses Strang splitting. Night states are computed for 131 energies in $3.5$--$16.5$\,MeV and the nadir angles $0.5^\circ$--$89.5^\circ$ in $1^\circ$ steps.

\paragraph{Events and exposure.} The $^8$B spectrum is that of ref.~\cite{Winter:2004kf}, and the ES cross sections are tree level with $\sin^2\theta_W=0.2312$ (radiative corrections~\cite{Bahcall:1995mm} change the cross sections by about 2\% and cancel in the asymmetry to first approximation). The detector response is the SK-IV resolution in total electron energy, $\sigma(E)=-0.05525+0.3162\sqrt{E}+0.04572E$ (MeV), with recoil kinetic energies 3.49--19.49\,MeV~\cite{Super-Kamiokande:2023jbt}. The night-time nadir distribution at Kamioka ($36.43^\circ$\,N) follows from the solar declination and hour angle for a circular orbit and uniform time weighting: the night fraction is $\nightFrac$, the Sun is never closer to the nadir than $\etaMin^\circ$, $\langle\eta\rangle=\etaMean^\circ$, and $\coreFracPct$ of the night exposure is on core-crossing chords. Entanglement measures are averaged over events with the weight $w_e(E)\Pee+w_\mu(E)(1-\Pee)$, where $w_{e,\mu}$ include spectrum, cross section and acceptance, and over the exposure. Since the measures other than $\Pee$ are non-linear, the state attributed to an event matters; we report values for exactly known energy and for the state conditioned on the energy with a Gaussian resolution $\sigma_E=1$\,MeV (section~\ref{sec:robust}).

\paragraph{Solving for the GMN.} The program of section~\ref{sec:measures} is solved on the support of $\rho$ by a log-barrier interior-point method written for this work: damped Newton steps on the self-concordant barrier of the three semidefinite and three second-order-cone constraints, with the barrier parameter increased until the duality-gap bound falls below $10^{-10}$. Rank-one states use the exact value $\min_kN_{k|{\rm rest}}(\rho)$. The solver reproduces the closed forms for pure states and vanishes on biseparable states (table~\ref{tab:validation}).

\paragraph{Validation.} Table~\ref{tab:validation} lists the checks: an independent integration of eq.~\eqref{eq:lindblad} with an adaptive eighth-order Runge--Kutta method, step-size convergence, the exact slab formula, the invariants of theorem~\ref{thm:unital} and eq.~\eqref{eq:purityloss}, propositions~\ref{prop:quad} and~\ref{prop:purity}, the closed-form measures against explicit three-qubit computations, and the GMN program on pure and biseparable states. Production weights, $^8$B spectrum and the five-shell Earth model are taken from the data tables distributed with PEANUTS~\cite{Gonzalo:2023mdh}.

% --- tab_inputs.tex
\begin{table}[t]
\centering
\small
\caption{Inputs of the baseline calculation.}
\label{tab:inputs}
\resizebox{\textwidth}{!}{\begin{tabular}{ll}
\toprule
Quantity & Value \\
\midrule
$\theta_{12},\theta_{13},\theta_{23},\dcp$ & $33.68^\circ$, $8.56^\circ$, $43.28^\circ$, $212^\circ$ (NuFIT 6.0, NO~\cite{Esteban:2024eli}) \\
$\Delta m^2_{21}$, $\Delta m^2_{31}$ & $7.49\times10^{-5}$, $2.513\times10^{-3}$\,eV$^2$ \\
Source & B16-GS98 $^8$B production profile~\cite{Vinyoles:2016djt}; spectrum of ref.~\cite{Winter:2004kf} \\
Earth & PREM~\cite{Dziewonski:1981xy}, ocean replaced by 2.6\,g\,cm$^{-3}$ crust; $Y_e=0.494/0.468$ \\
Detector & SK-IV resolution, $T_e=3.49$--$19.49$\,MeV~\cite{Super-Kamiokande:2023jbt}; Kamioka $36.43^\circ$\,N \\
Decoherence & $\Gamma_{ij}=\Gamma(E/10\,{\rm MeV})^n$, all $i\ne j$; classes M and V \\
\bottomrule
\end{tabular}}
\end{table}
% --- tab_validation.tex
\begin{table}[t]
\centering
\small
\caption{Validation of the numerical framework (maximum deviations).}
\label{tab:validation}
\begin{tabular}{lcc}
\toprule
Check & Deviation & Tolerance \\
\midrule
Exact-step / Strang propagation vs adaptive RK (DOP853) (M) & $8.1\times10^{-11}$ & $1\times10^{-8}$ \\
Exact-step / Strang propagation vs adaptive RK (DOP853) (M) & $4.8\times10^{-12}$ & $1\times10^{-8}$ \\
Exact-step / Strang propagation vs adaptive RK (DOP853) (V) & $8.3\times10^{-6}$ & $2\times10^{-5}$ \\
Step 25\,km vs 2\,km (M) & $3.0\times10^{-6}$ & $5\times10^{-5}$ \\
Step 25\,km vs 2\,km (V) & $4.1\times10^{-6}$ & $5\times10^{-5}$ \\
Trace conservation & $4.1\times10^{-14}$ & $1\times10^{-12}$ \\
Spectrum conservation (unitary) & $4.0\times10^{-14}$ & $1\times10^{-12}$ \\
Two-flavour slab vs exact formula & $2.2\times10^{-15}$ & $1\times10^{-12}$ \\
Majorisation $\rho_N\prec\rho_D$ (violation) (M) & $1.0\times10^{-16}$ & $1\times10^{-12}$ \\
Majorisation $\rho_N\prec\rho_D$ (violation) (V) & $1.0\times10^{-16}$ & $1\times10^{-12}$ \\
Purity-loss identity, eq.~\eqref{eq:purityloss} (M) & $7.4\times10^{-14}$ & $1\times10^{-10}$ \\
Concurrence--purity identity (prop.~\ref{prop:purity}) (M) & $4.1\times10^{-14}$ & $1\times10^{-12}$ \\
Concurrence--purity identity (prop.~\ref{prop:purity}) (V) & $6.0\times10^{-14}$ & $1\times10^{-12}$ \\
Quadratic $\Pee$--$\Cemt$ relation (prop.~\ref{prop:quad}) & $4.0\times10^{-14}$ & $1\times10^{-12}$ \\
Closed-form negativity vs $8\times8$ partial transpose & $1.1\times10^{-16}$ & $1\times10^{-12}$ \\
Pairwise concurrence vs Wootters & $1.9\times10^{-15}$ & $1\times10^{-6}$ \\
Closed-form negativity vs $8\times8$ partial transpose & $2.6\times10^{-8}$ & $1\times10^{-5}$ \\
GMN program, biseparable state & $4.2\times10^{-11}$ & $1\times10^{-6}$ \\
$\rho_D$ invariant in vacuum (both classes) & $2.2\times10^{-16}$ & $1\times10^{-14}$ \\
First-order theory vs numerics (median / max rel.) & 5\% / 38\% & -- \\
$A_{\rm DN}$ vs SK expectation ($-1.72\%$) & -1.59\% & -- \\
\bottomrule
\end{tabular}
\end{table}

\section{Results}\label{sec:results}

\subsection{Day state and day--night asymmetry}\label{sec:dayasym}

\begin{figure}[t]
\centering
\includegraphics[width=\textwidth]{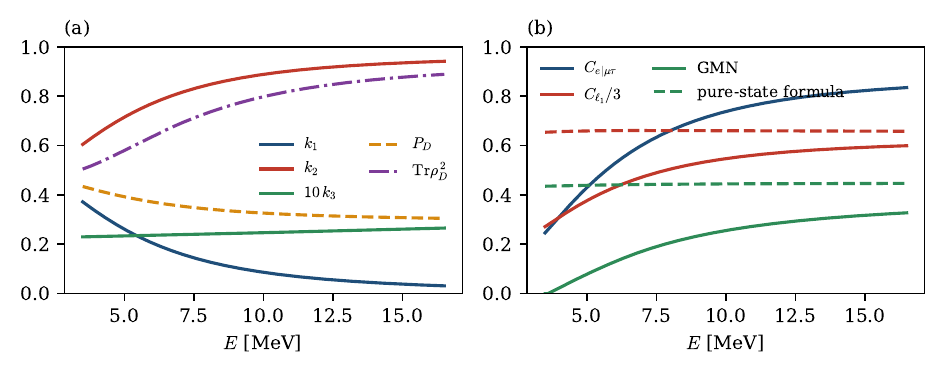}
\caption{Day state. (a) Production-averaged weights $k_i$ (B16-GS98), $P_D$ and purity versus energy. (b) Measures of the mixed state (solid) and the probability-only pure-state formulas evaluated at the same populations (dashed), which do not apply to this state.}
\label{fig:day}
\end{figure}

Table~\ref{tab:day} and figure~\ref{fig:day} show the day state. It is far from pure, $\tr\rho_D^2=\purEight$--$\purFourteen$ over 8--14\,MeV, while the flavour Shannon entropy is close to its maximum. The day-state GMN is about half of the value that the probability-only formula would assign to a pure state with the same populations: the event-weighted day GMN is $\GMND$, whereas the pure-state formula gives $\GMNpureD$, an overestimate by $\GMNoverPct$ (for $\Cl$ at 10\,MeV: $\ClOverPct$).

For unitary propagation the event-weighted regeneration is $\Delta\Pee=\dPeeE\times10^{-2}$. The predicted ES asymmetry for the SK-IV response is $A_{\rm DN}=\ADNes$ for the NuFIT value of $\Delta m^2_{21}$ and $\ADNesSevenFive$ for $7.5\times10^{-5}$\,eV$^2$, within $\SKdevPct$ of the SK expectation of $-1.72\%$, which was obtained with the full detector simulation and the amplitude fit~\cite{Super-Kamiokande:2023jbt}. At the probability level the asymmetry is $\ADNprob$. The Earth model enters mainly through the density near the detector: the three-layer model, whose top layer has 4.5\,g\,cm$^{-3}$, changes $A_{\rm DN}$ by $\threeLayerDevPct$, and keeping the PREM ocean layer by $\oceanDevPct$ (table~\ref{tab:robust}), as corollary~\ref{cor:blind} predicts.

% --- tab_day.tex
\begin{table}[t]
\centering
\small
\caption{Day state (B16-GS98 production average). In brackets: probability-only pure-state formulas at the same populations.}
\label{tab:day}
\resizebox{\textwidth}{!}{\begin{tabular}{cccccccc}
\toprule
$E$ [MeV] & $k_1,k_2,k_3$ & $P_e,P_\mu,P_\tau$ & $\tr\rho^2$ & $S$ [bit] & $\Cemt$ & $\Cl$ & GMN \\
\midrule
8 & 0.130, 0.846, 0.024 & 0.343, 0.388, 0.269 & 0.733 & 0.716 & 0.661 & 1.514 (1.983) & 0.207 (0.443) \\
10 & 0.086, 0.889, 0.025 & 0.326, 0.402, 0.272 & 0.799 & 0.587 & 0.738 & 1.642 (1.981) & 0.256 (0.445) \\
12 & 0.060, 0.914, 0.025 & 0.316, 0.410, 0.274 & 0.841 & 0.496 & 0.785 & 1.717 (1.979) & 0.288 (0.446) \\
14 & 0.044, 0.930, 0.026 & 0.310, 0.415, 0.275 & 0.868 & 0.432 & 0.813 & 1.763 (1.977) & 0.309 (0.446) \\
\bottomrule
\end{tabular}}
\end{table}

\subsection{Flavour entanglement between day and night}\label{sec:ent}

Table~\ref{tab:daynight} lists the entanglement of the solar state at day and at night: the $e|\mu\tau$ concurrence, the $\ell_1$ coherence and the GMN of the day state and of the night states after a mantle chord and a core-crossing chord, together with the event- and exposure-weighted averages at Kamioka. Solar neutrinos are flavour entangled by day as well as by night: the day state already has $\Cemt\simeq0.67$ and a GMN of about $0.2$, and Earth crossing changes the concurrence by about one per cent and the GMN by a few parts in a thousand on average. The purity is the same by day and by night, as unitary propagation requires.

% --- tab_daynight.tex
\begin{table}[t]
\centering
\small
\caption{Flavour entanglement at day and at night (unitary propagation, PREM with crust, NuFIT~6.0, exactly known energy). Night values for a mantle chord and a core-crossing chord; last rows: event- and exposure-weighted averages at Kamioka.}
\label{tab:daynight}
\begin{tabular}{llccccc}
\toprule
 & $E$ [MeV] & $\Pee$ & $\Cemt$ & $\Cl$ & GMN & $\tr\rho^2$ \\
\midrule
Day & 8 & 0.3428 & 0.6608 & 1.5143 & 0.2065 & 0.7333 \\
 & 10 & 0.3263 & 0.7384 & 1.6417 & 0.2558 & 0.7986 \\
 & 12 & 0.3164 & 0.7845 & 1.7169 & 0.2877 & 0.8405 \\
 & 14 & 0.3101 & 0.8132 & 1.7633 & 0.3093 & 0.8677 \\
\midrule
Night, mantle ($\eta=50^\circ$) & 8 & 0.3565 & 0.6722 & 1.5156 & 0.2080 & 0.7333 \\
 & 10 & 0.3413 & 0.7508 & 1.6425 & 0.2567 & 0.7986 \\
 & 12 & 0.3298 & 0.7957 & 1.7172 & 0.2880 & 0.8405 \\
 & 14 & 0.3262 & 0.8264 & 1.7639 & 0.3095 & 0.8677 \\
\midrule
Night, core ($\eta=20^\circ$) & 8 & 0.3476 & 0.6649 & 1.5146 & 0.2069 & 0.7333 \\
 & 10 & 0.3475 & 0.7555 & 1.6416 & 0.2565 & 0.7986 \\
 & 12 & 0.3402 & 0.8036 & 1.7167 & 0.2880 & 0.8405 \\
 & 14 & 0.3086 & 0.8119 & 1.7621 & 0.3088 & 0.8677 \\
\midrule
Event-weighted & day & 0.3409 & 0.6698 & 1.5284 & 0.2151 & 0.7469 \\
(SK exposure) & night & 0.3492 & 0.6766 & 1.5291 & 0.2158 & 0.7469 \\
\bottomrule
\end{tabular}
\end{table}

\begin{figure}[t]
\centering
\includegraphics[width=\textwidth]{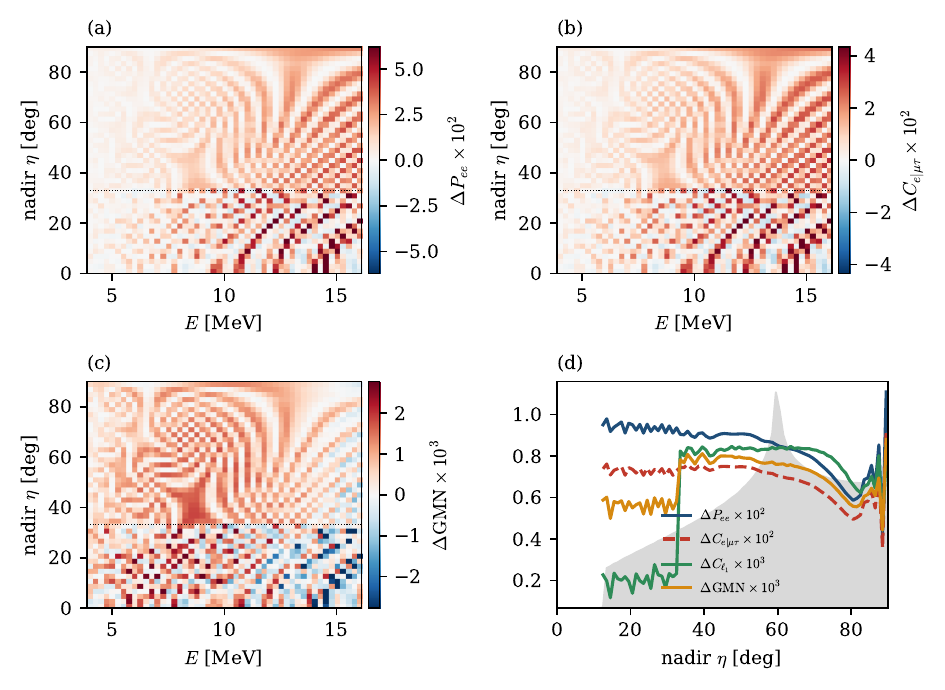}
\caption{Night $-$ day changes for unitary propagation (PREM with crust, NuFIT~6.0). (a)--(c) $\Delta\Pee$, $\Delta\Cemt$ and $\Delta$GMN over energy and nadir angle (the $2^\circ$ grid under-samples the oscillations of core-crossing chords). (d) Event-weighted changes versus nadir angle, scaled as indicated; grey: night-time exposure at Kamioka.}
\label{fig:maps}
\end{figure}

Figure~\ref{fig:maps} and table~\ref{tab:main} show the night--day changes. The map of $\Delta\Cemt$ is nearly indistinguishable from that of $\Delta\Pee$, as proposition~\ref{prop:quad} requires; the event-weighted changes are $\Delta\Cemt=\dCeE\times10^{-2}$ for exactly known energy and $\dCeS\times10^{-2}$ for $\sigma_E=1$\,MeV. The genuinely three-flavour quantities change by an order of magnitude less: $\Delta\Cl=\dClE\times10^{-3}$ and $\Delta{\rm GMN}=\dGMNE\times10^{-3}$ for exact energy, and $\dClS\times10^{-3}$ and $\dGMNS\times10^{-3}$ for $\sigma_E=1$\,MeV. The probability-only formula gives $\Delta{\rm GMN}_{\rm pure}=\dGMNpureE\times10^{-3}$, the opposite sign: it follows the smallest population, which the Earth lowers, whereas the GMN of the mixed state is controlled by the coherences. Purity and von Neumann entropy do not change (theorem~\ref{thm:unital}).

\paragraph{Two versus three flavours.} Table~\ref{tab:main} compares the full calculation with $\theta_{13}=0$ on identical inputs. Three-flavour mixing lowers $\Delta\Pee$ by $\dropPeePct$, essentially the factor $c_{13}^6$ at fixed production weights, but $\Delta\Cemt$ only by $\dropCePct$. It lowers the day-state GMN by $\dropGMNDPct$, mostly through the small third eigenvalue of $\rho_D$: a state of rank three lies closer to the biseparable set. At $\theta_{13}=0$ all correlations are fixed by $\Pee$ and $\theta_{23}$ (theorem~\ref{thm:embed}); with three flavours, the coherences involving $\nu_\mu$ and $\nu_\tau$ acquire a dependence on $\theta_{23}$ and $\dcp$ that $\Pee$ does not have.

% --- tab_main.tex
\begin{table}[t]
\centering
\small
\caption{Event- and exposure-weighted night $-$ day changes (unitary propagation): three flavours versus $\theta_{13}=0$, for exactly known energy and for $\sigma_E=1$\,MeV.}
\label{tab:main}
\begin{tabular}{lcccc}
\toprule
Quantity & 3$\nu$ exact & 3$\nu$, $\sigma_E$ & $\theta_{13}=0$ exact & $\theta_{13}=0$, $\sigma_E$ \\
\midrule
$\Delta\Pee\times10^{2}$ & 0.83 & 0.83 & 0.90 & 0.90 \\
$\Delta\Cemt\times10^{2}$ & 0.68 & 0.66 & 0.70 & 0.68 \\
$\Delta C_{\mu\tau}\times10^{2}$ & -0.86 & -0.86 & -0.90 & -0.90 \\
$\Delta\Cl\times10^{3}$ & 0.71 & 0.43 & 0.91 & 0.61 \\
$\Delta{\rm GMN}\times10^{3}$ & 0.70 & 0.60 & 1.78 & 1.68 \\
$\Delta{\rm GMN}_{\rm pure}\times10^{3}$ & -2.22 & -2.21 & -1.81 & -1.81 \\
Day GMN & 0.215 & -- & 0.294 & -- \\
$A_{\rm DN}$ (ES) & -1.60\% & -- & -1.69\% & -- \\
\bottomrule
\end{tabular}
\end{table}

\subsection{Decoherence inside the Earth}\label{sec:deco}

\begin{figure}[t]
\centering
\includegraphics[width=\textwidth]{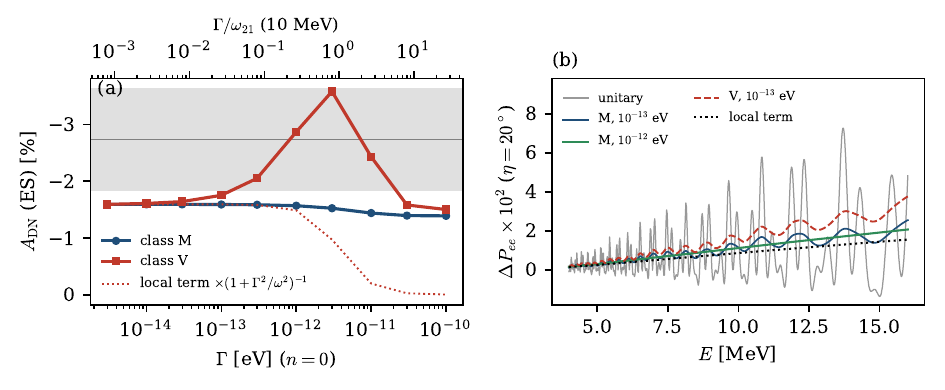}
\caption{Decoherence inside the Earth. (a) ES day--night asymmetry (SK-IV response, $\Delta m^2_{21}=7.5\times10^{-5}$\,eV$^2$) versus the rate $\Gamma$ ($n=0$) for classes M and V, with the SK-I--IV measurement ($1\sigma$ band) and the suppression factor of the local term in class V (dotted). The upper axis gives $\Gamma/\omega_{21}$ at 10\,MeV. (b) $\Delta\Pee$ at fixed energy for a core-crossing chord ($\eta=20^\circ$): unitary, class M, class V, and the local term of eq.~\eqref{eq:local}.}
\label{fig:deco}
\end{figure}

Figure~\ref{fig:deco} shows the ES asymmetry as a function of the decoherence rate. In class M it changes by $\ADNMjuno$ at $\Gamma=3\times10^{-13}$\,eV, the largest rate allowed by JUNO~\cite{Beccaria:2026juno}, by $\ADNMtwelve$ at $10^{-12}$\,eV, and by at most $\ADNMdevPct$ for $\Gamma\ge10^{-11}$\,eV. The residual comes from interference terms of the crustal discontinuities within a few tens of kilometres of the detector, which the SK resolution does not average and which decoherence removes once $1/\Gamma$ is shorter than their distance; the oscillations generated by the mantle and the core are already averaged by the resolution (figure~\ref{fig:deco}b). The measured asymmetry therefore cannot distinguish coherent from incoherent regeneration inside the Earth.

Class V behaves differently. The relaxation of eq.~\eqref{eq:relax} increases the asymmetry, to $\ADNVmax$ at $\Gamma\simeq\omega_{21}$; for $\Gamma\gg\omega_{21}$ the coherences are frozen in the mass basis (a Zeno effect), both the local term and the relaxation are suppressed, and the asymmetry returns towards its unitary value. Comparing with the SK-I--IV value at $\Delta m^2_{21}=7.5\times10^{-5}$\,eV$^2$, we use $A_{\rm th}(\Gamma)=-1.72\%\times A(\Gamma)/A(0)$ to remove the normalisation difference between our model and the SK expectation, and add the statistical and systematic errors in quadrature. Because the measured asymmetry lies above the expectation and class V can enlarge it, the data mildly prefer a non-zero rate, but $\Delta\chi^2\le\SKdchiMax$ over the whole range $10^{-14}$--$10^{-10}$\,eV for $n=-1,0,2$: the present data exclude no rate. Table~\ref{tab:bounds} collects the existing bounds; class V is excluded far below these rates by its effect in the Sun~\cite{Fogli:2007tx}, which the day--night effect tests independently of the solar interior.

% --- tab_bounds.tex
\begin{table}[t]
\centering
\small
\caption{Bounds on the decoherence coefficient $\gamma_0$ (GeV) for $\Gamma=\gamma_0(E/1\,{\rm GeV})^n$. In vacuum and in the crust the classes coincide.}
\label{tab:bounds}
\resizebox{\textwidth}{!}{\begin{tabular}{lcc}
\toprule
Analysis & $\gamma_0$ [GeV] & Medium \\
\midrule
Class V, $n=0$, solar + KamLAND (95\%)~\cite{Fogli:2007tx} & $6.7\times10^{-25}$ & Sun + reactor \\
Class V, $n=2$, solar + KamLAND (95\%)~\cite{Fogli:2007tx} & $4.7\times10^{-21}$ & Sun + reactor \\
$n=0$, KamLAND (95\%)~\cite{BalieiroGomes:2016ykp} & $6.8\times10^{-22}$ & crust \\
$n=0$, JUNO 207\,d, $\gamma_{21}=\gamma_{31}$ (90\%)~\cite{Beccaria:2026juno} & $2.87\times10^{-22}$ & crust \\
$n=-1$, JUNO 207\,d (90\%)~\cite{Beccaria:2026juno} & $1.10\times10^{-24}$ & crust \\
Class V, $n=0$, SK-I--IV $A_{\rm DN}$ (this work) & no exclusion ($\Delta\chi^2\le1.8$) & Earth \\
Class V, $n=0$, HK 10\,yr, with systematics (this work) & $2.5\times10^{-22}$ & Earth \\
Class M, any rate, SK and HK (this work) & none ($\Delta\chi^2_{\rm HK}\le0.54$) & Earth \\
\bottomrule
\end{tabular}}
\end{table}

\subsection{Entanglement and purity under decoherence}\label{sec:entdeco}

\begin{figure}[t]
\centering
\includegraphics[width=\textwidth]{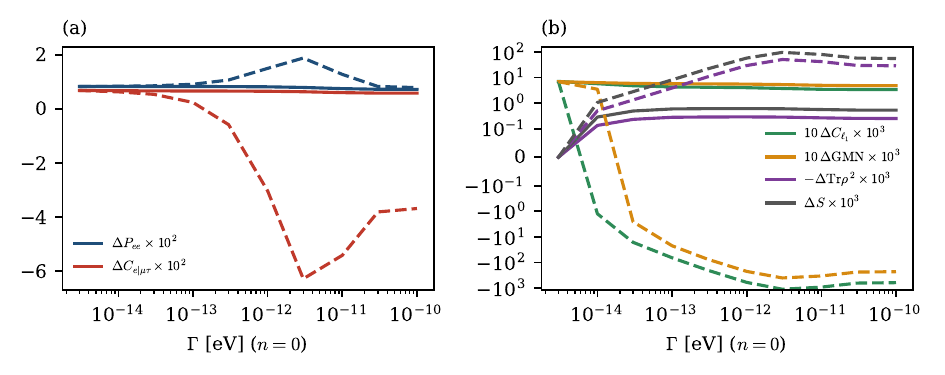}
\caption{Event-weighted night $-$ day changes (exact energy) versus the decoherence rate for class M (solid) and class V (dashed): (a) $\Delta\Pee$ and $\Delta\Cemt$; (b) $10\,\Delta\Cl$, $10\,\Delta$GMN, the purity loss $-\Delta\tr\rho^2$ and the entropy production $\Delta S$ (bit).}
\label{fig:entdeco}
\end{figure}

Figure~\ref{fig:entdeco} shows how decoherence changes the event-weighted night--day changes. In class M, $\Delta\Pee$ is essentially unchanged, but the state loses purity: at $\Gamma=10^{-12}$\,eV, $\Delta\tr\rho^2=\dpurM\times10^{-3}$ and $\Delta S=\dSM\times10^{-3}$\,bit, compared with zero for unitary propagation. The $e|\mu\tau$ concurrence then falls below the unitary relation, by the amount set by the purity loss (proposition~\ref{prop:purity}): $\Delta\Cemt=\dCeM\times10^{-2}$ against $\dCeE\times10^{-2}$. Decoherence acts on the Earth-generated coherences, so $\Cl$ and the GMN change by $\dClM\times10^{-3}$ and $\dGMNM\times10^{-3}$. Flavour entanglement and purity are thus sensitive to class-M decoherence where the asymmetry is not; they are, however, properties of the inferred state and not measured quantities. In class V the relaxation increases $\Delta\Pee$ and the entropy production by much more, and by equalising the mass populations it lowers the flavour coherences, so that $\Delta\Cemt$, $\Delta\Cl$ and $\Delta$GMN become negative for $\Gamma\gtrsim10^{-13}$\,eV.

\subsection{Prospects with systematic uncertainties}\label{sec:prospects}

\begin{figure}[t]
\centering
\includegraphics[width=\textwidth]{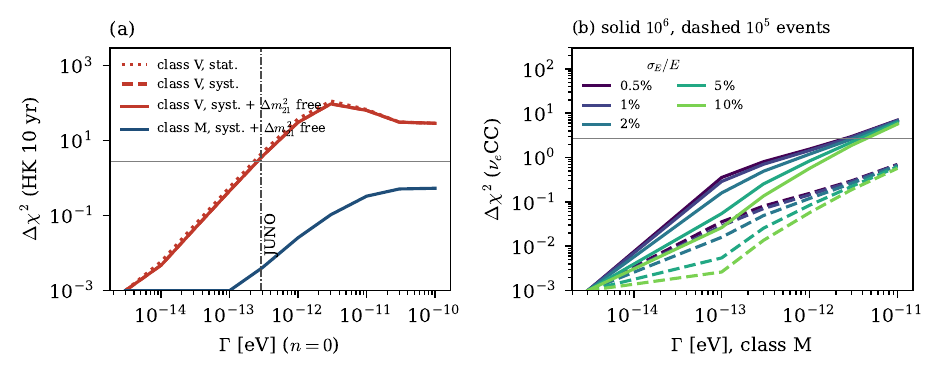}
\caption{(a) Projected $\Delta\chi^2$ for 10 years of HK versus the decoherence rate ($n=0$): class V with statistical errors only, with systematic pulls, and with $\Delta m^2_{21}$ also free; class M with systematics and $\Delta m^2_{21}$ free. Horizontal line: one-sided 95\% C.L.; dash-dotted: JUNO bound~\cite{Beccaria:2026juno}. (b) Class M in an idealised $\nu_e$ charged-current detector for energy resolutions 0.5--10\% and $10^5$ (dashed) or $10^6$ (solid) events.}
\label{fig:syst}
\end{figure}

Hyper-Kamiokande (HK) will detect about 130 ES events per day~\cite{Yano:2021icrc} and DUNE could detect $\gtrsim10^5$ $^8$B events with a 100\,kton-year exposure, including a $\nu_e$ charged-current channel~\cite{Capozzi:2018dat}. We use an Asimov $\chi^2$ in one day bin and six night nadir bins times 1\,MeV recoil-energy bins, with the SK-IV resolution and a flat background of 20\% of the mean day signal per bin. Systematic uncertainties enter as pulls with Gaussian priors and are profiled analytically: a 3\% flux and efficiency normalisation, a 2\% energy-scale and spectral-shape tilt, a 0.3\% day--night uncorrelated normalisation (the SK value~\cite{Super-Kamiokande:2023jbt}), a 5\% background normalisation and, optionally, $\Delta m^2_{21}$ with its NuFIT~6.0 $1\sigma$ prior. Because the decoherence rate is non-negative, we quote one-sided 95\% sensitivities ($\Delta\chi^2=2.71$), and because the class-V asymmetry is not monotonic in $\Gamma$ we scan the full range. Figure~\ref{fig:syst}a shows the result for 10 years of HK. Class V is probed from $\HKVstat$\,eV with statistics only, $\HKVsyst$\,eV with systematics and $\HKVsystdm$\,eV when $\Delta m^2_{21}$ is also free, up to the largest rate considered: the sensitivity is set by the nadir-angle shape of the relaxation, which normalisation, energy-scale and $\Delta m^2_{21}$ variations cannot mimic, and it matches the JUNO bound in the crust~\cite{Beccaria:2026juno}. Class M gives $\Delta\chi^2\le\HKMsystMax$ for any rate.

Figure~\ref{fig:syst}b asks what a detector would need to see class M. For an idealised $\nu_e$ charged-current detector (cross section $\propto E^2$, 0.5\,MeV bins, statistics only), $10^5$ events give $\Delta\chi^2\le\resMaxFive$ for any resolution and rate. With $10^6$ events class M becomes visible only for $\Gamma\gtrsim\resReachSixOne$\,eV at 1\% resolution and $\resReachSixTen$\,eV at 10\%, an order of magnitude above the rates allowed by JUNO. Better resolution helps little, because the interference terms that test coherence are generated mainly by the shallow crust, within the attenuation length of any realistic detector (corollary~\ref{cor:atten}). The day--night effect is therefore a probe of mass-basis decoherence, but not of energy-conserving decoherence, at any foreseeable detector.

\subsection{Experimental outlook for the entanglement change}\label{sec:pheno}

Because $\Delta\Cemt=G\,\Delta\Pee$, every measurement of the day--night asymmetry is a measurement of the night--day change of the $e|\mu\tau$ concurrence, with the event-weighted gain $G=\gainEv$. Table~\ref{tab:pheno} converts the SK-I--IV result and projected measurements into this change. The SK data give $\Delta\Cemt=(1.12\pm0.36)\times10^{-2}$, a $3.1\sigma$ indication that Earth crossing increases the flavour entanglement of solar neutrinos. Hyper-Kamiokande would reach $\sigHK\sigma$ ($\sigHKtw\sigma$) for the predicted value after 10 (20) years if the systematic error stays at the SK level, which then dominates; a $\nu_e$ charged-current detector with $10^5$ events, for which the asymmetry is not diluted by neutral currents, would reach $\sigCC\sigma$ from statistics alone~\cite{Capozzi:2018dat}. The quantities that are not fixed by $\Pee$ ($\Cl$, GMN, the $\mu\tau$ coherence) remain inaccessible: their changes, $\lesssim10^{-3}$, would require flavour-resolved coherent detection of $\nu_\mu$ and $\nu_\tau$, which neutral- and charged-current reactions do not provide. The phenomenologically accessible content of flavour entanglement in the day--night effect is thus the $e|\mu\tau$ concurrence, and its measurement is the asymmetry measurement.

% --- tab_pheno.tex
\begin{table}[t]
\centering
\small
\caption{Measurement of the night $-$ day change of the $e|\mu\tau$ concurrence through the asymmetry, $\Delta\Cemt=G\,\Delta\Pee$ with the event-weighted gain $G=0.822$. Projections: statistical error $2/\sqrt{N}$ combined with the SK systematic error for ES; the $\nu_e$CC row is statistics only.}
\label{tab:pheno}
\begin{tabular}{llcccc}
\toprule
Experiment & Channel & $A_{\rm DN}$ & $\sigma(A_{\rm DN})$ & $|A_{\rm DN}|/\sigma$ & $\Delta\Cemt\times10^2$ \\
\midrule
SK-I--IV (measured) & ES, data~\cite{Super-Kamiokande:2023jbt} & -2.74\% & 0.89\% & 3.1 & 1.12 $\pm$ 0.36 \\
HK, 10\,yr & ES, $4.7\times10^5$ ev. & -1.59\% & 0.43\% & 3.7 & 0.65 $\pm$ 0.18 \\
HK, 20\,yr & ES, $9.5\times10^5$ ev. & -1.59\% & 0.38\% & 4.2 & 0.65 $\pm$ 0.16 \\
$\nu_e$CC, $10^5$ ev. & CC, stat.\ only & -2.44\% & 0.63\% & 3.9 & 0.69 $\pm$ 0.18 \\
\bottomrule
\end{tabular}
\end{table}

\subsection{Decoherence and the solar--reactor comparison of $\Delta m^2_{21}$}\label{sec:dm21}

The comparison of $\Delta m^2_{21}$ measured with solar neutrinos, which in the next generation relies on the day--night asymmetry, and with reactor neutrinos is a test of new physics in matter~\cite{Capozzi:2018dat}; the two determinations have differed at about the $2\sigma$ level~\cite{Super-Kamiokande:2023jbt,Esteban:2024eli}. Decoherence inside the Earth changes the asymmetry and therefore biases the solar value. In our model, with the SK-IV response, $A_{\rm DN}\propto(\Delta m^2_{21})^{-\dmSlope}$, and inverting this relation for the decohered asymmetries of section~\ref{sec:deco} gives the shift of the inferred $\Delta m^2_{21}$ relative to its true value $7.5\times10^{-5}$\,eV$^2$. For class M the shift is $\dmMone$ at $\Gamma=10^{-13}$\,eV and $\dmMthree$ at $3\times10^{-13}$\,eV, the largest rate allowed by JUNO: the solar--reactor comparison is robust against energy-conserving decoherence, a direct consequence of corollary~\ref{cor:blind}. For class V the shift is $\dmVone$ and $\dmVthree$ at the same rates. It is negative, in the direction of the historical tension, and as large as the precision of about $\dmHK$ on $\Delta m^2_{21}$ that ten years of Hyper-Kamiokande would reach from the asymmetry alone (table~\ref{tab:pheno}). Universal class-V decoherence at these rates is excluded by its effect in the Sun (table~\ref{tab:bounds}), so the shift applies only to decoherence that acts in the Earth and not in the Sun; the point is that the day--night asymmetry cannot by itself distinguish such an effect from a lower $\Delta m^2_{21}$, and a discrepancy between solar and reactor values could have this origin. The nadir-angle dependence breaks the degeneracy, because the relaxation of eq.~\eqref{eq:relax} grows with chord length while a change of $\Delta m^2_{21}$ rescales the local term uniformly.

\subsection{Robustness}\label{sec:robust}

\paragraph{Energy information.} $\Pee$ is linear in $\rho$, and $C_{\alpha\beta}$, $\Cl$, $N_{\alpha|\beta\gamma}$ and the GMN are convex, so conditioning on less information can only lower them. For the night--day change this gives $\Delta Q_\sigma=\langle\Delta Q\rangle_{\rm exact}-J_N+J_D\le\langle\Delta Q\rangle_{\rm exact}+J_D$, with the Jensen gaps $J_X=\sum_xp_xQ(\rho_{X,x})-Q(\sum_xp_x\rho_{X,x})\ge0$. At $\sigma_E=1$\,MeV we find $J_D=\JDCl$ for $\Cl$, small compared with $\Delta\Cl$, so the exact-energy value bounds the signed change of $\Cl$ up to this amount. For the GMN, however, $J_D=\JDGMN$ is as large as $\Delta$GMN itself, because the day state varies quickly with energy below 8\,MeV; the exact-energy value is then not an informative bound, and the night--day change of the GMN is not a property of the neutrinos alone but of the information with which the state is assigned. Neither value bounds the magnitude of a negative change.

\paragraph{Parameters and models.} Table~\ref{tab:robust} lists one-at-a-time variants and the result of sampling the NuFIT~6.0 parameters from Gaussian distributions with their $1\sigma$ errors (48 samples). Quantities tied to $\Pee$ are stable: $\Delta\Cemt/\Delta\Pee$ stays within $\gainRange$. The genuinely three-flavour changes vary by factors of order two: $\Delta$GMN ranges over $\margGMNrange\times10^{-3}$ (68\% of samples) and is positive in $\margGMNposPct$ of the samples, while $\Delta\Cl$ is positive in only about four fifths; both respond most to $\theta_{23}$ and $\dcp$, which enter through a $\nu_\mu$--$\nu_\tau$ rotation of the state, and to the production density.

% --- tab_robust.tex
\begin{table}[t]
\centering
\small
\caption{Robustness of the exact-energy changes (unitary). GMN and $\Cl$ of variants and samples on a coarser energy grid.}
\label{tab:robust}
\resizebox{\textwidth}{!}{\begin{tabular}{lccccc}
\toprule
Variant & $\Delta\Pee\times10^2$ & $\Delta\Cemt\times10^2$ & $\Delta\Cl\times10^3$ & $\Delta$GMN$\times10^3$ & $A_{\rm DN}$ \\
\midrule
Baseline & 0.826 & 0.679 & 0.71 & 0.70 & -1.60\% \\
Three-layer Earth & 1.269 & 1.010 & 0.49 & 0.84 & -2.44\% \\
Five-shell Earth~\cite{Lisi:1997yc} & 0.943 & 0.772 & 0.66 & 0.74 & -1.82\% \\
PREM with ocean & 0.792 & 0.650 & 0.76 & 0.71 & -1.53\% \\
Single $n_e=100\,N_A$\,cm$^{-3}$ & 0.881 & 0.722 & 0.75 & 0.59 & -1.73\% \\
B16-AGSS09 & 0.828 & 0.680 & 0.71 & 0.70 & -1.60\% \\
$\theta_{23}=50^\circ$ & 0.826 & 0.679 & 1.26 & 1.09 & -1.60\% \\
$\dcp=0$ & 0.826 & 0.679 & 0.73 & 0.80 & -1.60\% \\
$\dcp=90^\circ$ & 0.826 & 0.679 & 1.23 & 1.09 & -1.60\% \\
NuFIT 6.0 w/o SK-atm & 0.827 & 0.679 & 0.94 & 0.93 & -1.60\% \\
NuFIT $1\sigma$ sampling (median, 68\%) & 0.81$^{+0.05}_{-0.03}$ & 0.66$^{+0.04}_{-0.04}$ & 0.76$^{+0.56}_{-0.86}$ & 0.73$^{+0.32}_{-0.38}$ & -1.57$^{+0.05}_{-0.09}$\% \\
\bottomrule
\end{tabular}}
\end{table}

\section{Discussion}\label{sec:discussion}

\paragraph{What the day--night asymmetry establishes.} The energy-averaged asymmetry is a property of the local matter eigenbasis at the detector (corollary~\ref{cor:blind}). It establishes the matter effect on solar neutrinos in the Earth, but not that the neutrino state remains coherent over Earth-scale distances: complete energy-conserving decoherence inside the Earth leaves it unchanged. Coherence along the chord is tested only by the interference terms, which carry the oscillatory energy and nadir dependence and the tomographic information~\cite{Bakhti:2020tcj}; finite energy resolution and decoherence act on them in the same way, and the resolution of current and planned detectors suppresses them before decoherence can. In this sense the coherent and incoherent pictures of Earth regeneration discussed in refs.~\cite{Dighe:1999id,vanLeusen:1999} differ only in terms that are averaged away.

\paragraph{What three flavours add.} The $e|\mu\tau$ concurrence is fixed by $\Pee$, the spectrum of $\rho$ and $P_{3\to e}$, and its night--day change re-expresses the asymmetry: the measured SK-I--IV value corresponds to $\Delta\Cemt\approx\SKdCe$ after the ES dilution. The correlations that a two-flavour treatment cannot contain, the split of the $e$-row coherence between $\nu_\mu$ and $\nu_\tau$, the $\mu\tau$ coherence, $\Cl$ and the GMN, depend on $\theta_{23}$ and $\dcp$; their night--day changes are of order $10^{-4}$--$10^{-3}$, depend on poorly known parameters, on the Earth model and on the energy information as much as on the physics, and are not observable. The CP phase enters only through these small terms.

\paragraph{Pure-state formulas.} Probability-only expressions are exact for pure states~\cite{Banerjee:2015mha,Jha:2020qxb,Li:2022zyc}. Applied to decohered states, for example in wave-packet treatments~\cite{Banerjee:2026tri,Konwar:2026res}, they coincide with the values of a pure state with the same probabilities and respond to the loss of coherence only through the probabilities. We have not repeated those calculations and do not claim that their conclusions are affected; for the solar state, the difference is a factor of about two in the GMN and the sign of its night--day change.

\paragraph{Limitations.} We assume complete mass decoherence before the Earth, adiabatic solar propagation and pure dephasing; relaxation in the mass basis~\cite{deHolanda:2019tuf} acts over the whole Sun--Earth path and is constrained by solar data. The Earth is spherically symmetric without crustal detail beyond the top layer, which matters at the few-per-cent level for the asymmetry~\cite{Bakhti:2020tcj}. The ES cross sections are tree level, the detector response is that of SK-IV without efficiency or background modelling, and the projections use statistical errors only.

\section{Conclusions}\label{sec:conclusions}

The day--night asymmetry measures how much Earth crossing changes the flavour entanglement of solar neutrinos, but not whether they remain coherent inside the Earth. We have analysed the day--night effect of $^8$B solar neutrinos in three flavours as an open quantum system, with a standard-solar-model source, PREM with a crustal top layer and the SK response. Decoherence whose Lindblad operators are functions of the local Hamiltonian acts on solar neutrinos only inside the Earth, and any Lindblad evolution with Hermitian jump operators produces entropy, so the night--day change of the von Neumann entropy witnesses decoherence. To first order in the Earth potential and to all orders in the decoherence rate, regeneration splits into a local term fixed by the density at the detector and interference terms that energy-conserving decoherence damps exponentially with distance. The energy-averaged asymmetry, $\ADNesSevenFive$ for the SK response, is therefore nearly blind to such decoherence: it changes by less than $\ADNMjuno$ for rates allowed by reactor data, and the measured asymmetry does not test coherence over Earth-scale distances. Mass-basis decoherence enlarges the asymmetry through relaxation; the SK data do not constrain it, while Hyper-Kamiokande could probe it down to $\HKVsystdm$\,eV inside the Earth, independently of the solar interior. The $e|\mu\tau$ concurrence is a function of $\Pee$ and the purity; its night--day change, $\dCeE\times10^{-2}$, re-expresses the asymmetry, and decoherence lowers it by twice the purity loss in the two-flavour limit. The SK data establish this increase of the flavour entanglement at $3.1\sigma$. Energy-conserving decoherence leaves the solar--reactor comparison of $\Delta m^2_{21}$ unbiased, whereas decoherence acting only in matter could shift the solar value by up to $\dmVthree$, comparable to the precision of Hyper-Kamiokande. The genuinely three-flavour correlations change by $10^{-4}$--$10^{-3}$, with values that depend on $\theta_{23}$, $\dcp$, the production density and the energy information. The mixed-state treatment is essential: probability-only formulas overestimate the day-state GMN by a factor of two and give the wrong sign of its change. Natural extensions are three-dimensional Earth models, the full energy-resolved likelihood of future detectors, relaxation models and decoherence induced by density fluctuations in the Earth~\cite{Jacobsson:2001zk}.

\acknowledgments
B.S.K., A.S.R. and V.K.N. acknowledge the support of their respective departments. The author B.S.K. thanks colleagues at Kirori Mal College for helpful discussions. Claude AI was used as an auxiliary tool to assist with language editing, grammar refinement, sentence structure, and programming support, while the core research, scientific methodology, validation, and interpretation of results were carried out by the authors.

\paragraph{Code and data.} The code that produces every number, table and figure is provided with this article [\href{https://doi.org/10.5281/zenodo.24774061}{doi:10.5281/zenodo.24774061}].

\appendix
\section{Proofs}\label{app:proofs}

\paragraph{Theorem~\ref{thm:unital}.} With Hermitian $L_k$, $\mathcal{D}(\mathbb{1})=0$, and the Lindblad generator is unital; the step maps and their composition $\Phi$ are unital CPTP maps. For unital channels the output is majorised by the input~\cite{Nielsen:2000}, which implies the inequalities for every Schur-concave function. For eq.~\eqref{eq:purityloss}, $\tr(\rho[H,\rho])=0$ and $\tr(\rho\,\mathcal{D}(\rho))=-\sum_{i\ne j}\Gamma_{ij}\tr(\rho\tilde P_i\rho\tilde P_j)=-\sum_{i\ne j}\Gamma_{ij}|\rho_{\tilde\imath\tilde\jmath}|^2$.

\paragraph{Closed forms (section~\ref{sec:measures}).} Tracing out $\tau$ leaves weight $P_\tau$ on $|00\rangle$, none on $|11\rangle$, and the block $\{|10\rangle,|01\rangle\}$; Wootters' formula for X states gives $C_{e\mu}=2|\rho_{e\mu}|$. The partial transpose on mode $e$ maps $|e\rangle\langle\mu|\to|000\rangle\langle110|$ and $|e\rangle\langle\tau|\to|000\rangle\langle101|$; the block on $\{|000\rangle,|110\rangle,|101\rangle\}$ has eigenvalues $0,\pm(|\rho_{e\mu}|^2+|\rho_{e\tau}|^2)^{1/2}$. For the GMN, the witness program $-\min{\rm Tr}(W\rho)$ over fully decomposable witnesses~\cite{Jungnitsch:2011} has the conic dual stated in section~\ref{sec:measures}; strong duality holds because the primal is strictly feasible. On $\mathcal{H}_1$ a state separable across $\alpha|\beta\gamma$ has $\rho_{\alpha\beta}=\rho_{\alpha\gamma}=0$, which is also the PPT condition, so the GMN vanishes exactly on biseparable states.

\paragraph{Proposition~\ref{prop:quad}.} $(\rho^2)_{ee}=\Pee^2+|\rho_{e\mu}|^2+|\rho_{e\tau}|^2$ gives $\Cemt^2=4[(\rho^2)_{ee}-\Pee^2]$, and $\rho_N^2=\sum_ik_i^2S|\nu_i\rangle\langle\nu_i|S^\dagger$ gives $(\rho_N^2)_{ee}=\sum_ik_i^2P_{i\to e}$. Unitarity of $SU$ gives $P_{1\to e}+P_{2\to e}=1-c$; eliminating $P_{1\to e}$ between $\Pee=\sum_ik_iP_{i\to e}$ and $\sum_ik_i^2P_{i\to e}$ yields eq.~\eqref{eq:quad}. Fact: $H=W\tilde HW^\dagger$ with $W=R_{23}\Gamma_\delta$ acting on the $(\mu,\tau)$ block, so every quantity built from the electron row of $SU$ is independent of $\theta_{23}$ and $\dcp$.

\paragraph{Proposition~\ref{prop:purity}.} A two-flavour state has Bloch vector $\bm r$ with $r_z=2\Pee-1$, $r_x^2+r_y^2=4|\rho_{e\mu}|^2=C^2$ and $\tr\rho^2=(1+|\bm r|^2)/2$. Unitary propagation conserves $|\bm r|$, which gives the unitary relation; the difference is $2\,\Delta\tr\rho^2$.

\paragraph{Theorem~\ref{thm:embed}.} At $\theta_{13}=0$, $U=R_{23}R_{12}$, $|\nu_3\rangle=|\tau'\rangle$, and $H$ is block diagonal in $\{e,\mu'\}\oplus\{\tau'\}$; expressing $|\mu'\rangle$ in the flavour basis gives the stated elements, and biseparability follows from the conditions of ref.~\cite{Dur:2000zz} restricted to $\mathcal{H}_1$.

\paragraph{Proposition~\ref{prop:firstorder}.} \emph{Class V.} In the mass basis, $\delta\rho_{ij}'=-(i\omega_{ij}+\Gamma_{ij})\delta\rho_{ij}-iV(x)(\Pi_e)_{ij}(k_j-k_i)$, so $\delta\rho_{ij}(L)=i(k_i-k_j)(\Pi_e)_{ij}\int_0^LV(x)e^{-(i\omega_{ij}+\Gamma_{ij})(L-x)}dx$. Integration by parts, with $V(0^-)=0$, gives $\int_0^LVe^{-(i\omega+\Gamma)(L-x)}dx=[V(L)-\Iint]/(i\omega+\Gamma)$ and eq.~\eqref{eq:drho}. \emph{Class M.} Let $W(x)$ diagonalise $H(x)$; to first order $W=\mathbb{1}+V(x)M$ with $M_{ij}=-(\Pi_e)_{ij}/\omega_{ij}$. In the local basis $\tilde\rho=W^\dagger\rho W$ obeys $\tilde\rho'=-i[\Lambda,\tilde\rho]-[W^\dagger W',\tilde\rho]+\mathcal{D}(\tilde\rho)$, with $\mathcal{D}$ diagonal. The entry jump gives $\tilde\rho_{ij}(0^+)=V(0^+)M_{ij}(k_i-k_j)$, the term $W^\dagger W'=V'M$ sources the coherences along the chord, and the coherences decay at $i\omega^m_{ij}+\Gamma_{ij}$; transforming back at the detector adds $-V(L)M_{ij}(k_i-k_j)$. Collecting terms gives eq.~\eqref{eq:drho}. \emph{Relaxation.} For $\Gamma\ne0$, adiabatic elimination of the coherences in class V gives the populations $k_i'=\sum_jR_{ij}(k_j-k_i)$ with the Lorentzian rate stated; in class M the $L_k$ commute with $H$ and no such term arises. Using $\omega^m$ in the phases resums the terms $\propto(\omega^m-\omega)L$ that are not small over Earth chords.

% --- bibliography generated by BibTeX with JHEP.bst from references.bib

\providecommand{\href}[2]{#2}\begingroup\raggedright\endgroup
\end{document}